\documentclass[aps,prl,twocolumn,superscriptaddress,floatfix]{revtex4-2}

\usepackage{amsmath,amssymb}
\usepackage{graphicx}
\usepackage[colorlinks=true,citecolor=blue,linkcolor=blue,urlcolor=blue]{hyperref}
\usepackage{xurl}

\newcommand{\supppage}[1]{\clearpage\thispagestyle{empty}%
  \noindent\vbox to 0pt{\vskip\dimexpr-1in-\voffset-\topmargin-\headheight-\headsep-\topskip\relax
    \hbox to 0pt{\hskip\dimexpr-1in-\hoffset-\ifodd\value{page}\oddsidemargin\else\evensidemargin\fi\relax\includegraphics[page=#1]{supplement}\hss}\vss}\clearpage}

\newcommand{\dd}{\mathrm{d}}
\newcommand{\cs}{c_s^2}
\newcommand{\avpt}{\langle p_T\rangle}
\newcommand{\Tf}{T_{\rm f}}
\newcommand{\Teff}{T_{\rm eff}}
\newcommand{\Nk}{\overline{N}_{\rm knee}}
\newcommand{\Nb}{\overline{N}}
\newcommand{\Nn}{N^{\rm norm}}
\newcommand{\Rout}{R_{\rm out}}
\newcommand{\Rside}{R_{\rm side}}
\newcommand{\Rlong}{R_{\rm long}}
\newcommand{\VHBT}{V_{\rm HBT}}
\newcommand{\KT}{K_T}

\begin{document}

\title{A Femtoscopic Knee as a Test of the Quark--Gluon Plasma Speed of Sound}

\author{M\'at\'e Csan\'ad}
\email{csanad@elte.hu}
\affiliation{ELTE E\"otv\"os Lor\'and University, Institute of Physics and Astronomy, P\'azm\'any P\'eter s\'et\'any 1/A, H-1117 Budapest, Hungary}

\begin{abstract}
The speed of sound of the quark--gluon plasma has been extracted from the rise of the mean transverse momentum $\avpt$ with multiplicity $N$ in ultracentral heavy-ion collisions. The extraction assumes that, above the multiplicity knee, events differ in entropy but not in transverse size. I show that boost-invariant perfect-fluid hydrodynamics is invariant under a space-time dilation for any equation of state, and that this symmetry makes every momentum-space slope carry the same universal factor $1-3x$, where $x$ is the size--multiplicity correlation. Ratios of momentum slopes cancel this factor, but they also cancel any part of the multiplicity variation that is unrelated to the fluid entropy. Femtoscopic radii carry a length scale and respond inhomogeneously: combining the dilation identities with an exact lifetime relation and the late-stage flow equation, I derive the leading multiplicity scaling of the homogeneity lengths. The approximately linear growth of the femtoscopic volume, $\VHBT\propto N$, must therefore break at the same knee as $\avpt$, with a reduced slope fixed by the measured $\avpt$ slope through an $x$-independent ratio. This femtoscopic knee can be searched for in a multiplicity-differential reanalysis of existing LHC data and tests the hydrodynamic interpretation of the ultracentral $\avpt$ rise independently of the unknown initial state.
\end{abstract}

\maketitle

\emph{Introduction.}---Two empirical regularities connect the size and the dynamics of the matter created in heavy-ion collisions. First, femtoscopic (Hanbury Brown--Twiss) homogeneity volumes $\VHBT\equiv\Rout\Rside\Rlong$, built from the Bertsch--Pratt radii, grow approximately linearly with the charged-particle multiplicity $N$ across collision energies and centralities~\cite{Lisa:2005dd,ALICE:2011dyt,CMS:2017mdg,Plumberg:2020jux}. Second, in ultracentral Pb+Pb collisions the mean transverse momentum rises with $N$ above the ``knee'' $\Nk\equiv\Nb(0)$, where $\Nb(b)$ is the mean multiplicity at impact parameter $b$; beyond it, $N$ grows only through fluctuations at fixed $b$~\cite{Das:2017ned}. This rise has been used to extract the squared speed of sound $\cs=\dd p/\dd\varepsilon$ (pressure $p$, energy density $\varepsilon$) at an effective temperature $\Teff\simeq\avpt/3$~\cite{Gardim:2019xjs,Gardim:2019brr,CMS:2024sgx,ALICE:2025rtg},
\begin{equation}
  \cs(\Teff) = \frac{\dd\ln\avpt}{\dd\ln N}\bigg|_{N>\Nk}.
  \label{eq:cs}
\end{equation}

The extraction rests on a premise about the initial state: above the knee, events are assumed to differ in total entropy but not in transverse size. How well this holds, and how strongly the result depends on initial-state fluctuations and on the centrality estimator, is under active study~\cite{ALICE:2025rtg,Nijs:2023bzv,Gardim:2024zvi,Gavassino:2025bts,Alqahtani:2026edr,ATLAS:2024jvf}. The underlying physics is the well-known anticorrelation between initial size and $\avpt$ at fixed multiplicity~\cite{Broniowski:2009fm,Bozek:2012fw}, which reduces the slope in Eq.~\eqref{eq:cs} by a factor $1-3x$, where $x\equiv\dd\ln R_0/\dd\ln N$ is the logarithmic slope of the initial transverse size $R_0$ with $N$ among events at fixed $b$~\cite{Zhou:2025bwu}.

Here I show that femtoscopy, whose radii are sensitive to the stiffness of the equation of state (EoS)~\cite{Pratt:2008qv}, provides a test of this extraction that does not depend on the unknown initial state. The argument proceeds in three steps. First, I show that perfect-fluid (non-dissipative) hydrodynamics has an exact dilation symmetry that fixes how every observable depends on $x$, leaving any single momentum-space slope degenerate between $x$ and the EoS. Second, I derive analytically how the femtoscopic radii scale with $N$ above the knee. Third, I show that this implies a ``femtoscopic knee'': the slope of $\VHBT$ must drop at $\Nk$, by an amount tied to the measured $\avpt$ slope through a ratio that is independent of $x$. Observing this knee would support the hydrodynamic origin of the $\avpt$ rise independently of the initial state, while a deeper knee would correct the extracted $\cs$ for multiplicity variations not carried by the fluid entropy.

\emph{Dilation symmetry.}---Consider perfect-fluid hydrodynamics, $\partial_\mu T^{\mu\nu}=0$ in Minkowski coordinates $x^\mu$, with $T^{\mu\nu}=(\varepsilon+p)u^\mu u^\nu-p\,g^{\mu\nu}$ and an arbitrary EoS $p(\varepsilon)$ ($\hbar=c=k_B=1$). The EoS sets an energy scale but no length scale, and every term of the equations contains exactly one derivative. Hence, if the temperature and velocity fields $T(x)$ and $u^\mu(x)$ form a solution, so do $T(x/\ell)$ and $u^\mu(x/\ell)$ for any $\ell>0$, since the divergence of the corresponding $T^{\mu\nu}$ is $\ell^{-1}(\partial_\mu T^{\mu\nu})(x/\ell)=0$. In boost-invariant Milne coordinates (proper time $\tau$, transverse position $\mathbf{x}_\perp$, space-time rapidity $\eta_s$), the map $x^\mu\to\ell x^\mu$ leaves $\eta_s$ unchanged and reads
\begin{equation}
  T_\ell(\tau,\mathbf{x}_\perp)=T(\tau/\ell,\mathbf{x}_\perp/\ell),\quad
  u^\mu_\ell(\tau,\mathbf{x}_\perp)=u^\mu(\tau/\ell,\mathbf{x}_\perp/\ell).
  \label{eq:dilation}
\end{equation}
Under this map the isotherm $T=\Tf$ at the kinetic freeze-out temperature $\Tf$, where particles are emitted, is dilated by $\ell$, with the same $T$ and $u^\mu$ at corresponding points. The Cooper--Frye hypersurface element $\dd\Sigma_\mu\propto\tau\,\dd^2x_\perp$ scales as $\ell^3$ while the integrand is unchanged, so the momentum spectrum is multiplied by $\ell^3$ without changing shape. Hence every intensive momentum-space observable $\mathcal{M}$ (mean momenta, spectral shapes, flow harmonics) is invariant, the multiplicity scales as $N\to\ell^3N$, and every homogeneity length $L$ at fixed pair momentum $\KT=|\mathbf{p}_{T,1}+\mathbf{p}_{T,2}|/2$ scales as $L\to\ell L$.

Let us now apply this to events that start at a common time $\tau_0$ without transverse flow, with initial entropy density $s(\tau_0,\mathbf{x}_\perp)=s_0\,\varphi(\mathbf{x}_\perp/R_0)$ of fixed shape $\varphi$, normalized as $\varphi(0)=1$ so that $s_0$ is the central value. For a perfect fluid the entropy per unit rapidity, $S\equiv\tau\!\int\!\dd^2x_\perp\,s\,u^\tau\propto s_0\tau_0R_0^2$, is conserved; since $s$ decreases along every flow line, its flux through the isotherm $T=\Tf$ equals $S$, while the ratio of pion and entropy densities there is fixed. Hence $N\propto S$, and the events can be labeled by $N$ and $R_0$ instead of $s_0$ and $R_0$. The dilation maps the initial data $(s_0,R_0,\tau_0)$ onto $(s_0,\ell R_0,\ell\tau_0)$, since $s$ is unchanged at corresponding points; intensive observables can therefore depend only on $s_0$ and $\tau_0/R_0$. Moreover, at $\tau\ll R_0$ the expansion is one-dimensional: with $D\equiv u^\mu\partial_\mu$ and the Euler equation, $Du^r\simeq-\cs\,\partial_r\ln s$, so near the center $u^r\sim\cs\tau r/R_0^2$ and the transverse expansion rate is $\sim\cs\tau^2/R_0^2$ times the longitudinal one, $1/\tau$; the rarefaction from the edge reaches only a fraction $\mathcal{O}(c_s\tau/R_0)$ of the profile. Hence $s\tau={\rm const}$ in early times, and $s_0$ and $\tau_0$ enter only through $s_0\tau_0$, up to $\mathcal{O}(\tau_0/R_0)$. Together, every momentum-space observable $\mathcal{M}$, and every homogeneity length $L$ in units of $R_0$, depends only on $s_0\tau_0/R_0\propto N/R_0^3$:
$\mathcal{M}(N,R_0)=\mathcal{M}(\nu)$ and $L(N,R_0)=R_0\,\tilde L(\nu)$, with $\nu\equiv N/R_0^3$. Along the family, $\dd\ln\nu/\dd\ln N=1-3x$. With $a_X\equiv\dd\ln X/\dd\ln N$ for any quantity $X$, and $a_X^{(0)}$ its value at $x=0$ (events differing only in $s_0$: \emph{pure rescaling}), one obtains
\begin{align}
  a_{\mathcal{M}} &= \frac{\dd\ln\mathcal{M}}{\dd\ln\nu}\,\frac{\dd\ln\nu}{\dd\ln N} = a_{\mathcal{M}}^{(0)}(1-3x), \nonumber\\
  a_L &= x+\frac{\dd\ln\tilde L}{\dd\ln\nu}\,\frac{\dd\ln\nu}{\dd\ln N} = x+a_L^{(0)}(1-3x).
  \label{eq:dilslopes}
\end{align}
For a volume $V$ built from three lengths this becomes $a_V=3x+a_V^{(0)}(1-3x)$. Then the following three proportionalities hold:
\begin{equation}
  a_{\mathcal{M}},\quad 1-3a_L,\quad 1-a_V \;\propto\; (1-3x),
  \label{eq:universal}
\end{equation}
each with its pure-rescaling ($x=0$) value as the constant. The opposite limit, $x=1/3$, is \emph{pure dilation}: events are dilated copies of each other, and all three quantities in Eq.~\eqref{eq:universal} vanish, i.e., $a_{\mathcal{M}}=0$, $a_L=1/3$, and $a_V=1$.

Three consequences follow. (i)~\emph{Momentum-space degeneracy.} For the mean transverse momentum, $a_{\avpt}=A\,\cs(\Teff)(1-3x)$ with $A\equiv a^{(0)}_{\avpt}/\cs(\Teff)$ close to unity~\cite{Gardim:2019xjs}. Ref.~\cite{Zhou:2025bwu} obtained the factor $1-3x$ in an effective-fluid picture; Eq.~\eqref{eq:dilslopes} shows that in perfect-fluid hydrodynamics it is common to all momentum-space observables, exact for $\tau_0\propto R_0$ and, at a common $\tau_0$, to about $0.003$ in the slopes for $|x|\le0.05$~\cite{SM}. Every momentum-space slope thus determines only a product $a_{\mathcal{M}}^{(0)}(1-3x)$, so no single momentum observable separates $x$ from the EoS. Since all of them carry the same factor, ratios of momentum slopes (e.g., between hadron species) are $x$-independent, $a_{\mathcal{M}_1}/a_{\mathcal{M}_2}=a^{(0)}_{\mathcal{M}_1}/a^{(0)}_{\mathcal{M}_2}$. However, if part of the variation of $N$ is not carried by the fluid entropy and is uncorrelated with $X$ and $R_0$ at fixed $S$, the slopes of the conditional means $\langle\ln X\rangle_N$ become $a_X=\chi\,\dd\ln X/\dd\ln S$, with a common $\chi\equiv\dd\langle\ln S\rangle_N/\dd\ln N<1$~\cite{SM}. Ratios of momentum slopes cancel $\chi$; the length terms in Eq.~\eqref{eq:universal} do not, as $1-a_V=1-\chi\,\dd\ln V/\dd\ln S$ is not proportional to $\chi$. Femtoscopy thus tests directly whether the multiplicity growth is carried by the entropy ($\chi=1$). (ii)~\emph{Below the knee.} In near-central collisions just below the knee, where $N$ changes mainly through the impact parameter and the overlap region grows nearly self-similarly, events are close to pure dilation; this reproduces the empirical $\VHBT\propto N$ together with a nearly flat $\avpt$~\cite{SM}. (iii)~\emph{Limits.} Shear viscosity $\eta$, pre-equilibrium dynamics, and hadronic rescattering introduce length scales such as $\eta/(sT)$; they break the symmetry only at the order of the Knudsen numbers, e.g., $\eta/(sTR_0)$, which fall as $N^{-1/3}$ under dilation, so the identities become exact for large systems. For realistic shear and bulk viscosity, pure dilation moves $(a_{\avpt},a_{\VHBT})$ only from $(0,1)$ to $(0.03,1.08)$~\cite{SM}.

Equation~\eqref{eq:dilslopes} fixes the $x$ dependence but not $a_{\mathcal{M}}^{(0)}$ itself; a nonzero $a_{\avpt}^{(0)}$ requires transverse flow built up by pressure gradients. In a three-dimensional Hubble flow~\cite{Csorgo:2003ry}, for instance, the spectral shape at fixed $\Tf$ is independent of $N$ and $\cs$, so $a_{\avpt}=0$ for every EoS~\cite{SM}.

\emph{Femtoscopic slopes under pure rescaling.}---It suffices to determine the pure-rescaling  slopes $a_L^{(0)}$ of the radii, since Eq.~\eqref{eq:dilslopes} yields the $x$ dependence. For this, let us use two further exact relations and a late-stage approximation.

The first relation is a rescaling symmetry. For constant $\cs$, the pressure is $p\propto T^{1+1/\cs}$, so $T^{\mu\nu}$ is homogeneous in $T$. Multiplying the initial temperature by $\lambda$ at fixed $\tau_0$, profile shape, and initial flow then yields an exact solution $(\lambda T,u^\mu)$ with the same velocity field at all times, and $N\propto s\propto\lambda^{1/\cs}$. A higher-multiplicity event thus follows the same flow history and freezes out later, where the original solution reaches $\Tf/\lambda$.

The second relation fixes the lifetime for an arbitrary EoS. Azimuthal symmetry and regularity at $r=0$ make the radial four-velocity an odd function of $r$, so near the center $u^r=H(\tau)\,r+\mathcal{O}(r^3)$, defining the transverse flow gradient $H$. The expansion rate $\theta\equiv\nabla_\mu u^\mu=(\tau r)^{-1}\partial_\mu(\tau r\,u^\mu)$ [in coordinates $(\tau,r,\phi,\eta_s)$] is then $\theta=1/\tau+\partial_ru^r+u^r/r=1/\tau+2H$ at $r=0$, where $u^\tau=1+\mathcal{O}(r^2)$. Entropy conservation, $\nabla_\mu(su^\mu)=0$, i.e., $Ds=-s\theta$, reduces at the center, where $D=\partial_\tau$, to $\dd\ln s_c/\dd\tau=-\theta$ for $s_c(\tau)\equiv s(\tau,r{=}0)$. Integrated up to the time $\tau_f$ at which the center reaches $\Tf$, this gives
\begin{equation}
  \ln s(\Tf)=\ln s_0-\ln\frac{\tau_f}{\tau_0}-2\int_{\tau_0}^{\tau_f}\!H(\tau;N)\,\dd\tau.
\end{equation}
The left-hand side depends only on the fixed $\Tf$, not on $N$. Under pure rescaling, $N\propto S\propto s_0$ at fixed $R_0$, $\varphi$, and $\tau_0$, so $\dd\ln s_0/\dd\ln N=1$. Differentiating with respect to $\ln N$ therefore gives $0=1-a_\tau-2H_f\tau_f\,a_\tau-I_H$, i.e.,
\begin{equation}
  a_\tau\equiv\frac{\dd\ln\tau_f}{\dd\ln N}=\frac{1-I_H}{1+2\omega},\qquad
  I_H\equiv2\!\int_{\tau_0}^{\tau_f}\!\frac{\partial H}{\partial\ln N}\,\dd\tau,
  \label{eq:lifetime}
\end{equation}
with $\omega\equiv H_f\tau_f$ and $H_f\equiv H(\tau_f)$. For constant $\cs$ the rescaling symmetry gives $\partial H/\partial\ln N=0$, hence $I_H=0$. For the lattice EoS, higher-$N$ events are hotter and therefore stiffer, so $I_H>0$ and the lifetime grows more slowly; Eq.~\eqref{eq:lifetime} is verified numerically in Ref.~\cite{SM}.

For the evolution of $H$: the radial Euler equation, $(\varepsilon+p)Du^r=-\partial_rp-u^rDp$, simplifies with $\dd p=\cs\,\dd\varepsilon$, $D\varepsilon=-(\varepsilon+p)\theta$, and $\dd\varepsilon/(\varepsilon+p)=\dd\ln s$ to $Du^r=-\cs\,\partial_r\ln s+\cs\,\theta\,u^r$. Near the center, $\ln s=\ln s_c-r^2/(2R_c^2)$, defining the local width $R_c(\tau)$, and $Du^r=(\dot H+H^2)\,r$, so
\begin{equation}
  \dot H+H^2=\frac{\cs}{R_c^2}+\cs H\Big(\frac1\tau+2H\Big).
\end{equation}
At late times the gradient term is subleading, $\cs/R_c^2\ll H^2$, and the equation gives
\begin{equation}
  \frac{\dd\ln H}{\dd\ln\tau}=\frac{\tau\dot H}{H}=\cs-(1-2\cs)\,\omega .
  \label{eq:Hlate}
\end{equation}

Finally let us connect $H_f$ and $\tau_f$ to the radii. In the saddle-point approximation for strong flow~\cite{Makhlin:1987gm}, at fixed $\Tf$ and $\KT$, $\Rlong\simeq\tau_f\sqrt{\Tf/m_T}$ and $\Rside\simeq\sqrt{\Tf/m_T}/H_f$, with $m_T=(m_\pi^2+\KT^2)^{1/2}$. Hence $a_{\rm long}\simeq a_\tau$ and $a_{\rm side}\simeq-\dd\ln H_f/\dd\ln N$ (emission away from the center adds to $a_{\rm long}$~\cite{SM}). For constant $\cs$ the flow history does not depend on $N$, so $H_f$ changes only because $\tau_f$ does. Using Eqs.~\eqref{eq:lifetime} and~\eqref{eq:Hlate} with $I_H=0$:
\begin{align}
  a_{\rm long}^{(0)}&=\frac{1}{1+2\omega},  \label{eq:radii}\\
  a_{\rm side}^{(0)}&=-\frac{\dd\ln H}{\dd\ln\tau}\Big|_f a_\tau=\frac{(1-2\cs)\,\omega-\cs}{1+2\omega}=\frac{\omega}{1+2\omega}-\cs .\nonumber
\end{align}
In the combination $V\equiv\Rside^2\Rlong$ the flow parameter $\omega$ cancels immediately:
\begin{equation}
  2a_{\rm side}^{(0)}+a_{\rm long}^{(0)}=1-2\cs .
  \label{eq:aV}
\end{equation}
Without pressure, Eq.~\eqref{eq:Hlate} gives free streaming and $V\propto N$; the pressure terms slow the decay of $H$, so $V\propto N^{1-2\cs}$.

\emph{The role of femtoscopy.}---Equations~\eqref{eq:aV} and~\eqref{eq:universal} give $1-a_V=2\cs(1-3x)$, which has the same form as $a_{\avpt}=A\,\cs(1-3x)$. The volume slope thus depends on $x$ and the EoS through the same combination as $\avpt$. This motivates the ratio
\begin{equation}
  \Xi_V\equiv\frac{1-a_V}{2a_{\avpt}}=\frac{1-a_V^{(0)}}{2a_{\avpt}^{(0)}},
  \label{eq:Xi}
\end{equation}
where the second equality follows from Eq.~\eqref{eq:universal} and holds for any $x$ and for any volume made of three lengths. In the late-stage limit with $A=1$, Eq.~\eqref{eq:aV} gives $\Xi_V=1$ for $V=\Rside^2\Rlong$, i.e., $a_{\rm long}+2a_{\rm side}+2a_{\avpt}=1$. Eq.~\eqref{eq:Xi} thus already implies a reduction of the volume slope above the knee: $a_V=1-2\Xi_Va_{\avpt}\approx0.5$ for $\Xi_V\approx1$ and the measured $a_{\avpt}\approx0.24$, well below unity.

\begin{figure}[t]
\centering
\includegraphics[width=\columnwidth]{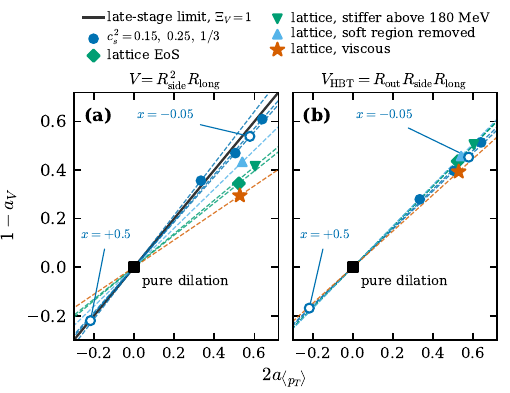}
\caption{Pure-rescaling slopes from (1+1)D hydrodynamics~\cite{SM} in the $(2a_{\avpt},1-a_V)$ plane, for (a)~$V=\Rside^2\Rlong$ and (b)~$\VHBT=\Rout\Rside\Rlong$ (thermal pions, $\KT=0.3$~GeV). By Eq.~\eqref{eq:universal}, a size--multiplicity correlation $x$ moves a point along the dashed ray joining it to the pure-dilation point at the origin; the open circles show $x=-0.05$ and $+0.5$ for $\cs=0.25$. Each ray has slope $\Xi_V$. Solid line in (a): late-stage limit $\Xi_V=1$. All points are perfect fluids except the star (shear and bulk viscosity), whose ray is approximate, because viscosity moves the pure-dilation point slightly off the origin.}
\label{fig:rays}
\end{figure}

Figure~\ref{fig:rays} shows the geometry behind Eq.~\eqref{eq:Xi}: in the $(2a_{\avpt},1-a_V)$ plane, where Eq.~\eqref{eq:Xi} reads $1-a_V=\Xi_V\cdot2a_{\avpt}$, $x$ moves a point along the dashed ray through the pure-dilation point at the origin, while the EoS and dissipation set the ray's slope $\Xi_V$. To narrow $\Xi_V$ and test its robustness under realistic thermodynamics, dissipation, and event-by-event granularity, I evaluate these slopes for thermal pions in (1+1)D perfect-fluid and second-order viscous hydrodynamics~\cite{Denicol:2012cn,Denicol:2014vaa} with the HotQCD lattice EoS~\cite{HotQCD:2014kol}, and in event-by-event (2+1)D perfect-fluid hydrodynamics across five Monte Carlo Glauber/TRENTo-type initial-state models~\cite{Moreland:2014oya} (all details and tables are in Ref.~\cite{SM}).

Numerically, for $V=\Rside^2\Rlong$ [Fig.~\ref{fig:rays}(a)], $\Xi_V$ stays close to unity for every constant $\cs$ and changes little when the lattice EoS is stiffened above 180~MeV, but is lowered considerably by the soft crossover below 180~MeV (where late-stage transverse gradients weaken while $\avpt$ has already largely settled~\cite{SM}) and further by viscosity. For $\VHBT=\Rout\Rside\Rlong$ [Fig.~\ref{fig:rays}(b)], all equations of state considered numerically fall in a narrow band: at $\KT=0.3$~GeV, $\Xi_{\rm HBT}\equiv\Xi_{\VHBT}\in[0.7,0.9]$ across perfect-fluid and viscous (1+1)D runs and pure rescaling of fluctuating (2+1)D profiles. A one-dimensional analysis measures an angle-averaged radius $R_{\rm 1D}$; Eq.~\eqref{eq:Xi} holds for $R_{\rm 1D}^3$ too, with $\Xi_{\rm 1D}$ in the same band for the lattice-based EoS but lower for constant $\cs$~\cite{SM}. Increasing $\KT$ from $0.3$ to $0.5$~GeV shifts $\Xi_{\rm HBT}$ upward by about $0.1$ in all cases computed~\cite{SM}. In fluctuating (2+1)D events, a joint regression recovers the dilation exponent $-3$ of Eq.~\eqref{eq:dilslopes}, and $\Xi_{\rm HBT}$ is independent of the initial-state model within uncertainties~\cite{SM}.

This has three consequences. First, neither volume lifts the degeneracy with respect to the stiffness of the plasma above the crossover, where $\Teff$ lies: a stiffer EoS there, combined with a larger $x$, produces practically the same pair $(a_{\avpt},a_V)$. Second, the measured pair determines $\Xi_V$, which is independent of the initial state and, for $V=\Rside^2\Rlong$, probes instead the softness of the crossover region below about 180~MeV, to which $\avpt$ is insensitive. Third, individual radii retain information that $\avpt$ lacks: by Eq.~\eqref{eq:universal}, $1-3a_{\rm long}=(1-3x)(1-3a_{\rm long}^{(0)})$ with $a_{\rm long}^{(0)}$ tied to the lifetime response through $\omega$ and $I_H$ [Eq.~\eqref{eq:lifetime}] and to the shape of the freeze-out surface~\cite{SM}, so $\Rlong$ can separate $x$ from $\cs$ once this response is modeled.

\begin{figure}[t]
\centering
\includegraphics[width=\columnwidth]{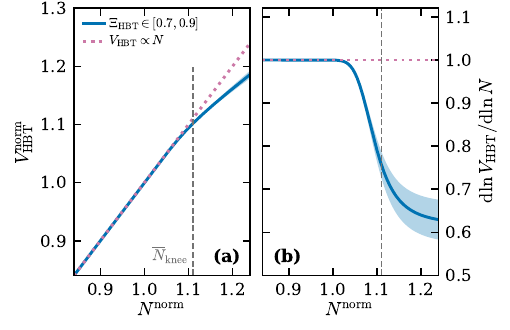}
\caption{Illustrative femtoscopic knee from Eqs.~\eqref{eq:genknee}--\eqref{eq:kneedepth}, combining the CMS charged-hadron parameters $a_{\avpt}=0.241$, $\Nk=1.11$, and $\sigma=0.0272$~\cite{CMS:2024sgx} with the thermal-pion hydrodynamic band $\Xi_{\rm HBT}\in[0.7,0.9]$ at $\KT=0.3$~GeV~\cite{SM}. (a)~Normalized $\VHBT=\Rout\Rside\Rlong$ versus normalized multiplicity, with $b_{\VHBT}=1$ below the knee and $a_{\VHBT}=1-2\Xi_{\rm HBT}a_{\avpt}\approx0.57\text{--}0.66$ above it (solid curve: $\Xi_{\rm HBT}=0.8$), independent of $x$. Dotted: continuation of $\VHBT\propto N$. (b)~Local logarithmic slope.}
\label{fig:knee}
\end{figure}

\emph{The femtoscopic knee.}---The most direct consequence concerns the change of slope at the knee. Generalizing the knee parametrization of Refs.~\cite{Das:2017ned,CMS:2024sgx} to any observable $X$,
\begin{equation}
  X^{\rm norm}(\Nn)=\langle\Nb|\Nn\rangle^{b_X}\bigg(\frac{\Nn}{\langle\Nb|\Nn\rangle}\bigg)^{a_X},
  \label{eq:genknee}
\end{equation}
separates the slope $b_X$ generated by varying the impact parameter below the knee from the slope $a_X$ generated by fluctuations at fixed geometry above it; here $\Nn$ is normalized as in Ref.~\cite{CMS:2024sgx}, $X^{\rm norm}\equiv X/X|_{\Nn=1}$, and $\langle\Nb|\Nn\rangle$ is the mean of $\Nb(b)$ over events with given $\Nn$, for uniformly distributed $\Nb\le\Nk$ and Gaussian fluctuations of width $\sigma$ at fixed $b$~\cite{Das:2017ned}; it approaches $\Nn$ below the knee and $\Nk$ above it. Below the knee, approximate pure dilation gives $b_{\VHBT}\approx1$ (confirmed to $1.00\text{--}1.04$ in (2+1)D impact-parameter scans~\cite{SM}). Above it, Eq.~\eqref{eq:Xi} gives, for any $x$,
\begin{equation}
  a_V=1-2\,\Xi_V\,a_{\avpt}.
  \label{eq:kneedepth}
\end{equation}
The volume slope must therefore drop at the same $\Nk$ as the $\avpt$ slope rises, from about one to a value fixed by the measured $a_{\avpt}$ and the hydrodynamically computed $\Xi_V$ (Fig.~\ref{fig:knee}, illustrated for $\KT=0.3$~GeV; because $\Xi_{\rm HBT}$ rises with $\KT$, a deeper knee is predicted at higher $\KT$). Quantitative comparison via Eq.~\eqref{eq:kneedepth} requires evaluating $\Xi_V$ at the same $\KT$ and with the same $\avpt$ species and kinematic acceptance as the data.

Because $\Xi_V$ does not depend on $x$, this prediction does not require knowing the initial state. It tests whether the $\avpt$ rise above the knee is the hydrodynamic response of a fixed-shape fluid to entropy fluctuations. Alternatives in which part of the multiplicity variation is unrelated to the fluid entropy---for instance fluctuations in particle production at fixed entropy, or centrality-estimator effects not mediated by the entropy~\cite{ALICE:2025rtg,Nijs:2023bzv}---dilute $a_V$ and $a_{\avpt}$ by the common factor $\chi<1$ of consequence~(i); this shifts the point $(2a_{\avpt},1-a_V)$ of Fig.~\ref{fig:rays} off its ray through the origin, violating Eq.~\eqref{eq:kneedepth}. Such a violation is itself a measurement. If both slopes are taken against the same $N$, Eq.~\eqref{eq:kneedepth} holds for the slopes with respect to $S$, $a_X/\chi$, so that $1-a_V/\chi=2\Xi_Va_{\avpt}/\chi$, and
\begin{equation}
  \chi=a_V+2\,\Xi_V\,a_{\avpt},\qquad
  \cs(\Teff)=\frac{a_{\avpt}}{A\,\chi\,(1-3x)},
  \label{eq:chi}
\end{equation}
which generalizes Eq.~\eqref{eq:cs}, with $x$ now the size correlation with $S$, as given by initial-state models. A knee shallower than predicted ($\chi>1$) cannot arise from dilution and would instead indicate an $N$-dependent freeze-out, stronger dissipation than considered here, or a nonhydrodynamic origin of the $\avpt$ rise. The femtoscopic knee also differs qualitatively from the saturation of radii observed in high-multiplicity $pp$ collisions~\cite{ATLAS:2015dqi,ATLAS:2022wvk}: the slope is reduced, not removed, and its value is tied to $\avpt$.

\emph{Measurement.}---Two experimental issues have to be discussed. The first is a possible multiplicity dependence of the kinetic freeze-out temperature, $\vartheta\equiv\dd\ln\Tf/\dd\ln N$: a lower $\Tf$ lengthens the lifetime, so the radii respond strongly to $\vartheta$ while $\avpt$ responds only weakly. If freeze-out occurs where the hadronic scattering rate equals the expansion rate, the resulting shift of $a_{\VHBT}$ above the knee, and hence of $\chi$, is an order of magnitude smaller than the predicted slope drop in a model-dependent estimate~\cite{SM}. As a drift raises $\chi$, opposite to dilution, $\Tf(N)$ should be monitored with identified-hadron spectra in the same multiplicity classes.

The second issue is the source shape and the required precision. In L\'evy-type fits~\cite{Csorgo:2003uv} the scale $R$ and the L\'evy index $\alpha$ are correlated, so radii should be compared at a common $\alpha$ or fitted jointly across multiplicity classes. Under pure dilation, Eq.~\eqref{eq:dilation} maps the entire emission function onto a rescaled copy and leaves the source shape, hence $\alpha$, unchanged; any multiplicity dependence of $\alpha$ below the knee therefore points to dilation-breaking scales such as resonance decay lengths or hadronic rescattering (beyond small overlap-shape changes with $b$). Over the ultracentral range, the predicted knee amounts to a few-percent difference in $\VHBT$---percent-level changes in the individual radii---between multiplicity classes. Correlated systematic uncertainties largely cancel in such ratios, and self-correlations are avoided by determining $N$ and the pairs in separate pseudorapidity windows. L\'evy femtoscopy has already been performed by CMS on the Pb+Pb data set used for the speed-of-sound measurement~\cite{CMS:2023xyd}. A quantitative study with hadronic afterburners, resonance decays, and identified particles is left for future work.

\emph{Conclusions.}---An exact dilation symmetry of perfect-fluid hydrodynamics shows that the initial size--multiplicity correlation enters every momentum-space slope through the same factor $1-3x$, so no single momentum observable can separate it from the speed of sound. Femtoscopic radii obey the same symmetry with an extra length dimension; with an exact lifetime relation and the late-stage flow equation, this yields the multiplicity scaling of the homogeneity lengths and the $x$-independent ratio $\Xi_V$. The main consequence is a femtoscopic knee: where $\avpt$ starts to rise, the growth of $\VHBT$ with $N$ must slow down by an amount fixed by the measured $\avpt$ slope, more strongly at higher $\KT$. Measuring it, with identified spectra controlling $\Tf$, distinguishes three outcomes. A knee as predicted confirms the hydrodynamic origin of the speed-of-sound signal independently of the initial state; a deeper knee measures, through Eq.~\eqref{eq:chi}, the part of the multiplicity variation not carried by the entropy and corrects the extracted $\cs$ accordingly; a shallower knee would challenge the hydrodynamic interpretation of the $\avpt$ rise itself.

\begin{acknowledgments}
This work was supported by the National Research, Development and Innovation Office (NKFIH) of Hungary under grants \mbox{2026-4.1.1-}\allowbreak\mbox{MISSZI\'OK-2026-00005} and NKKP \mbox{ADVANCED}~152097. The author thanks G. Giacalone for the discussion on this topic. The AI assistants Claude Opus 5.5 (Anthropic) and Gemini 4 Neon (Google) were used for assistance with analytic cross-checks, numerical code, and the preparation and editing of the manuscript; the author verified all results and takes full responsibility for the content.
\end{acknowledgments}

\emph{Code and data availability}.---
Codes and simulation results supporting this article are available at~\cite{FKcode}.

\clearpage
\onecolumngrid
\supppage{1}\supppage{2}\supppage{3}\supppage{4}\supppage{5}\supppage{6}

\end{document}